\documentclass[final,compress,3p,times]{elsarticle}

\usepackage{lipsum}
\makeatletter
\def\ps@pprintTitle{%
\let\@oddhead\@empty
\let\@evenhead\@empty
\def\@oddfoot{}%
\let\@evenfoot\@oddfoot}
\makeatother

\usepackage{graphicx}
\usepackage{amssymb}
\usepackage{amsmath}
\usepackage{multicol}
\usepackage{xcolor}
\usepackage{hyperref}

\begin{document}

\begin{frontmatter}
\title{Measurement of System-Size Dependence of Baryon versus Meson Directed Flow at RHIC}


\author{
B.~E.~Aboona$^{61}$,
J.~Adam$^{20}$,
G.~Agakishiev$^{35}$,
I.~Aggarwal$^{47}$,
M.~M.~Aggarwal$^{47}$,
Z.~Ahammed$^{68}$,
A.~Aitbayev$^{35}$,
I.~Alekseev$^{6,43}$,
E.~Alpatov$^{43}$,
A.~K.~Alshammri$^{36}$
% ...
}

\address{\rm{(STAR Collaboration)}}

% ...
\address{$^{6}$Alikhanov Institute for Theoretical and Experimental Physics NRC "Kurchatov Institute", Moscow 117218}
% ...
\address{$^{20}$Czech Technical University in Prague, FNSPE, Prague 115 19, Czech Republic}
% ...
\address{$^{35}$Joint Institute for Nuclear Research, Dubna 141 980}
\address{$^{36}$Kent State University, Kent, Ohio 44242}
% ...
\address{$^{43}$National Research Nuclear University MEPhI, Moscow 115409}
% ...
\address{$^{47}$Panjab University, Chandigarh 160014, India}
% ...
\address{$^{61}$Texas A\&M University, College Station, Texas 77843}
% ...
\address{$^{68}$Variable Energy Cyclotron Centre, Kolkata 700064, India}
% ...

\begin{abstract}
Directed flow ($v_{1}$) measurements in high-energy heavy-ion collisions, across various centralities and system sizes, provide valuable insights into baryon stopping, constraints on electromagnetic field effects, and key properties of the created medium, such as its transport characteristics and electrical conductivity. We present the rapidity dependence of directed flow, $v_{1}(y)$, and its slope, $dv_{1}/dy$, for $\pi^{\pm}$, $K^{\pm}$, $p$, and $\bar{p}$ as functions of centrality in Au+Au and isobar (Ru+Ru and Zr+Zr) collisions at a center-of-mass energy per nucleon pair of $\sqrt{s_{\mathrm{NN}}}=200$~GeV, and in U+U collisions at $\sqrt{s_{\mathrm{NN}}}=193$~GeV, measured by the STAR experiment at the Relativistic Heavy Ion Collider (RHIC). In mid-central collisions, we observe a clear system-size dependence of the proton-antiproton directed-flow differences, $\Delta v_1(p_T)$ and $\Delta(dv_1/dy)$, following the ordering U+U $>$ Au+Au $>$ isobar collisions, while the corresponding observables for mesons ($\pi^\pm$ and $K^\pm$) remain largely system independent. In contrast, the particle-antiparticle sum of $v_1$ remains largely independent of system size for all particle species studied. Hydrodynamic calculations incorporating baryon transport and electromagnetic effects qualitatively reproduce the observed trends.



\end{abstract}

\end{frontmatter}


\section*{Introduction}


A key objective in relativistic heavy-ion collisions is to explore strongly interacting matter under extreme conditions, where quarks and gluons form a deconfined quark-gluon plasma (QGP)~\cite{Collins:1974ky,Chin:1978gj,Kapusta:1979fh,Anishetty:1980zp,BRAHMS:2004adc,PHOBOS:2004zne,STAR:2005gfr,PHENIX:2004vcz}. The QGP also existed in the early universe during the first microseconds after the Big Bang, when baryon density inhomogeneities~\cite{Harrison:1968zza} and strong electromagnetic fields~\cite{Grasso:2000wj,Kandus:2010nw} may have been present. Although the origins and characteristics of these phenomena differ between the early universe and heavy-ion collisions~\cite{Skokov:2009qp,Shen:2025unr}, these collisions provide a laboratory to investigate the interplay of net-baryon transport and diffusion, electromagnetic-field effects, and the evolution of the QGP.

In high-energy nuclear collisions, the collective motion of produced particles is characterized by the Fourier coefficients ($v_n$) of their azimuthal distributions relative to the plane defined by the impact parameter and beam direction~\cite{Ollitrault:1992bk,Poskanzer:1998yz}, serving as a sensitive probe of QGP properties. Directed flow, the rapidity-odd component of the first-harmonic coefficient $v_1$, is particularly sensitive to the initial density configurations and the equation of state of the system~\cite{Singha:2016mna}. The directed-flow difference between oppositely charged particles has been proposed as a probe of electromagnetic-field effects, while the difference between baryons and antibaryons is sensitive to baryon stopping and transport, including diffusion~\cite{Gursoy:2014aka,Gursoy:2018yai,Parida:2025ddt,Demircik:2026ctl,Panda:2026lgj}. This sensitivity arises from the distinct response of baryons and mesons to the initial conditions and subsequent evolution of the medium. Recent hydrodynamic studies have shown that meson directed flow is primarily governed by the collective expansion of a tilted source, whereas baryon directed flow remains sensitive to the initial net-baryon distribution, baryon stopping, and subsequent baryon transport~\cite{Bozek:2022svy,Du:2022yok,Parida:2023ldu}. Consequently, directed-flow splitting and its system-size dependence provide particularly sensitive probes of these mechanisms and of the interplay between conserved-charge transport and electromagnetic fields. Although kaon observables can provide indirect information on baryon stopping and transport~\cite{BRAHMS:2002efn,STAR:2008med}, protons carry baryon number and therefore provide a more direct probe of net-baryon transport, whereas the response of meson directed flow to baryon stopping is more indirect and may involve the coupled transport of other conserved charges. The underlying transport of baryon number can involve different microscopic mechanisms, including valence-quark and baryon-junction transport~\cite{STAR:2024lvy}. STAR measurements in Au+Au and isobar (Ru+Ru and Zr+Zr) collisions~\cite{STAR:2023jdd} reveal that $\Delta (dv_{1}/dy)$ for charged kaons and protons change sign with centrality, being positive in central collisions and negative in peripheral ones. This centrality-dependent sign change has been interpreted in terms of the competing contributions of electromagnetic fields and baryon transport from the incident nuclei. Moreover, the magnitude of the directed-flow splitting has been observed to vary with the electric-charge and strangeness differences of the particle combinations, underscoring its sensitivity to the interplay between conserved-charge transport and electromagnetic fields~\cite{STAR:2023bzh}. STAR has also reported system-size independence of $v_1$ for unidentified hadrons, suggesting a common hydrodynamic evolution driven by a tilted source~\cite{STAR:2008jgm,STAR:2011gzz}.

In this letter, we present the centrality dependence of the directed flow $v_{1}$ and its slope, $dv_{1}/dy$, for $\pi^{\pm}$, $K^{\pm}$, and $p(\bar{p})$. We further examine the particle-antiparticle difference and sum of directed flow, defined as
\begin{equation}
\Delta v_{1} \equiv v_{1}^{\mathrm{particle}} - v_{1}^{\mathrm{antiparticle}},
\qquad
\sum v_{1} \equiv v_{1}^{\mathrm{particle}} + v_{1}^{\mathrm{antiparticle}},
\end{equation}
for each hadron species and collision system. The corresponding slope differences and sums are defined analogously. The analysis is based on minimum-bias (MB) data collected by the STAR experiment in Au+Au (recorded in 2014 and 2016) and isobar (Ru+Ru and Zr+Zr, recorded in 2018) collisions at $\sqrt{s_{\mathrm{NN}}}$ = 200 GeV, and in U+U (recorded in 2012) collisions at 193 GeV, at the BNL Relativistic Heavy Ion Collider (RHIC). The centrality dependence of $\Delta v_1$ in Au+Au and isobar collisions has been reported previously~\cite{STAR:2023jdd}. In this work, we present the individual-particle $dv_1/dy$ and particle–antiparticle-summed $\sum (dv_1/dy)$ results for $\pi^{\pm}$, $K^{\pm}$, and $p(\bar p)$, as well as the $p_T$ dependence of $\Delta v_1$ and $\sum v_1$ for Au+Au, isobar, and U+U collisions. The addition of the U+U data provides a third collision system and substantially extends the system-size range, enabling a systematic study of the system-size dependence of baryon and meson directed flow. At a given centrality, these collision systems differ substantially in the number of participating and spectator nucleons. In terms of the maximum number of participating nucleons, U+U collisions extend the range by approximately 20\% relative to Au+Au collisions, while Au+Au collisions reach roughly twice the maximum number of participating nucleons in isobar collisions~\cite{STAR:2022nvh,STAR:2008med,STAR:2021mii}. These differences provide an opportunity to investigate the system-size dependence of the aforementioned effects.

\begin{figure}[htbp]
\centering
\includegraphics[width=\columnwidth]{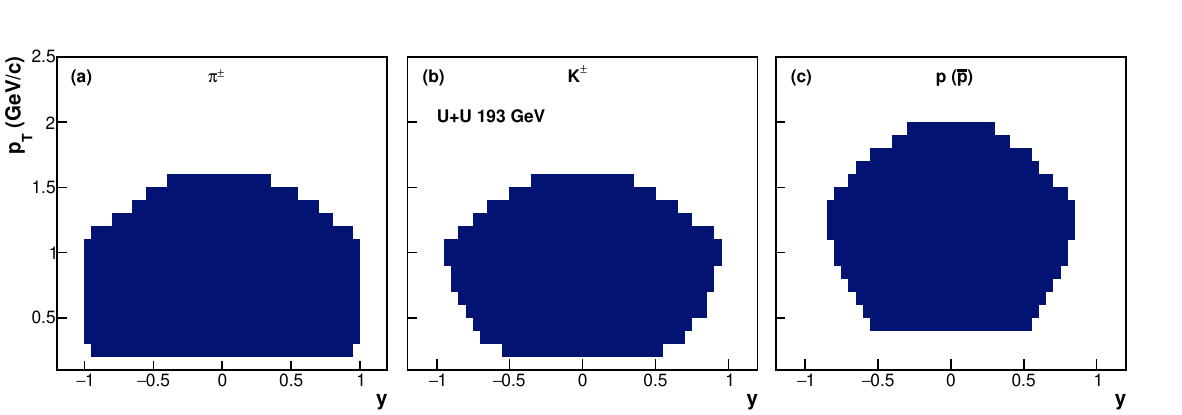}
\caption{Kinematic acceptance in transverse momentum ($p_T$) versus rapidity ($y$) for $\pi^\pm$ (panel a), $K^\pm$ (panel b), and $p (\bar{p})$ (panel c) in U+U collisions at $\sqrt{s_{\mathrm{NN}}}=193$~GeV.}
\label{fig0}
\end{figure}

\section*{Experimental Setup and Data Analysis}

\subsection*{Event and Track Selection}
The Time Projection Chamber (TPC), STAR’s primary tracking detector, operates in a uniform 0.5 T magnetic field and provides full azimuthal coverage with pseudorapidity acceptance of $|\eta|<1$~\cite{STAR:2002eio,Anderson:2003ur}. Charged particles within pseudorapidity $|\eta| < 0.5$ detected by the TPC are used to determine collision centrality via matching Monte Carlo Glauber simulations~\cite{STAR:2008med}. The longitudinal vertex position ($V_z$) is required to be within $|V_z| < 50$ cm for U+U collisions, $|V_z| < 30$ cm for Au+Au collisions, and $-35 < V_z < 25$ cm for isobar collisions, depending on the mean and width of $V_z$ distributions. Additionally, the difference between the vertex positions determined by the TPC and the Vertex Position Detector (VPD)~\cite{Llope:2003ti} is required to be less than 3 cm for U+U and Au+Au collisions, and less than 5 cm for isobar collisions. This requirement ensures consistency between the collision vertices reconstructed from midrapidity TPC tracks and the forward/backward activity in the VPD, helping to reject so-called “pile-up” events that are from a different beam crossing than the triggered event. The radial distance of the vertex from the beam axis is required to be less than 2 cm for all three systems. The numbers of good events after event-quality selection are 2.2 billion, 3.5 billion, and 250 million for Au+Au, isobar (Ru+Ru and Zr+Zr), and U+U collisions, respectively.

A TPC track is required to have more than 15 hit points for reconstruction. To suppress contamination from secondary decays, the distance of closest approach (DCA) to the primary vertex is required to be less than 3 cm for U+U and isobar collisions, and less than 2 cm for Au+Au collisions. This requirement is stricter for Au+Au collisions to reduce backgrounds associated with the presence of the Heavy Flavor Tracker (HFT) detector during the 2014 and 2016 runs. A pseudorapidity cut of $|\eta| < 1$ is applied to ensure uniform acceptance, and the transverse momentum ($p_{\mathrm{T}}$) range is varied by particle species to maintain good purity. Particle identification is performed using the ionization energy loss ($dE/dx$) measured in the time projection chamber (TPC) and the mass squared ($m^2$) calculated from the reconstructed momentum, track length, and flight time measured by the time-of-flight (TOF) detector~\cite{Bonner:2003bv,Llope:2012zz,Chen:2024aom}. Tracks are selected by requiring that their measured $dE/dx$ lies within $2\sigma$ ($|n\sigma| < 2$) of the expectation from the Bichsel parameterization for each particle species~\cite{Bichsel:2006cs}. Pions, kaons, and protons are selected using the ranges $-0.01 < m^2 < 0.10$, $0.20 < m^2 < 0.35$, and $0.8 < m^2 < 1.0$ GeV$^2$/$c^4$, respectively. In addition, to ensure high particle identification purity, the upper momentum limits are set to 2 GeV/$c$ for protons and 1.6 GeV/$c$ for pions and kaons. The lower transverse momentum ($p_{\mathrm{T}}$) thresholds are 0.4 GeV/$c$ for protons and 0.2 GeV/$c$ for pions and kaons. Overall, these selection criteria result in a particle identification purity exceeding 99\% for all particle species studied. The kinematic acceptance in $p_T$ and rapidity ($y$) for $\pi^\pm$, $K^\pm$, and $p$ ($\bar{p}$) after applying the track and particle selection criteria is shown in Fig.~\ref{fig0} for U+U collisions at $\sqrt{s_{\mathrm{NN}}}=193$~GeV.

\subsection*{Analysis Method}

The directed flow coefficient $v_{1}$ of identified particles is measured using the event-plane method~\cite{Poskanzer:1998yz}:
\begin{equation}
v_{1} = \langle \cos (\varphi - \Psi_{1}) \rangle / R_{\Psi_{1}},
\end{equation}
\noindent
where $\varphi$ is the azimuthal angle of the particle, and the average is taken over all particles of interest in each event and over all events. The first-order event-plane angles, $\Psi_{1}^{\mathrm{East}}$ and $\Psi_{1}^{\mathrm{West}}$, are independently reconstructed using the azimuthal energy-deposition patterns measured by the East and West Zero Degree Calorimeter Shower Maximum Detectors (ZDC-SMDs), located at $|\eta|>6.3$~\cite{zdc-thesis}. The two subevent-plane vectors are combined after accounting for their opposite directed-flow orientations. The sign convention is fixed by defining the projectile-spectator deflection as positive. The resolution of the combined event plane, $R_{\Psi_{1}}$, is determined from the East-West event-plane correlation, $\langle \cos(\Psi_{1}^{\mathrm{West}} - \Psi_{1}^{\mathrm{East}}) \rangle$, using the standard Bessel-function relation~\cite{Poskanzer:1998yz}. For collisions in 10--40\% centrality, the resulting resolution is approximately 25\% for isobar collisions, 40\% for Au+Au, and 45\% for U+U collisions. The large pseudorapidity gap ($|\Delta\eta| \gtrsim 5$) between the ZDC-SMDs and the TPC significantly suppresses nonflow correlations from jets, resonances, and other short-range effects~\cite{STAR:2011gzz,STAR:2014clz}.

\subsection*{Systematic uncertainties}

Systematic uncertainties in $v_{1}(y,p_{T})$ and $dv_1/dy$ are assessed by varying the selection criteria for events, tracks, and particle identification. The variations include changes to the $V_{z}$ selection, the number of TPC hit points, the DCA cut, the TPC $n\sigma$ requirement, and the TOF $m^{2}$ range. For each source, the default selection ($v_1^{\mathrm{def}}$) is compared to alternative selections ($v_1^{\mathrm{alt}}$), and the associated systematic uncertainty is taken as $\sigma_{\text{sys}} = |v_1^{\mathrm{def}} - v_1^{\mathrm{alt}}|/\sqrt{2}$, assuming the alternative corresponds to a random cut variation~\cite{Lyons:1991ldh}. Each variation is first tested with the Barlow method~\cite{Barlow:2002yb}; only those exceeding the expectation from statistical fluctuations are retained. The accepted $\sigma_{\text{sys}}$ values are then added in quadrature to obtain the total systematic uncertainty. The uncertainty in $dv_1/dy$ and in $v_1(p_{T})$ also includes variations from fitting over the full rapidity range $|y| < 0.8$ compared to fits restricted to positive or negative $y$. Assuming these variations capture the minimum and maximum plausible range, this source of systematic uncertainty is evaluated as $\sigma_{\text{sys}} = |v_1^{\mathrm{def}} - v_1^{\mathrm{alt}}|/\sqrt{12}$ and is added in quadrature with the contributions from the selection-cut variations. The systematic uncertainties associated with individual sources are typically in the range of $1-28\%$, depending on the particle species and analysis selection. Furthermore, as a cross-check, $a_{1}=\langle \sin(\varphi - \Psi_{1})\rangle$ was studied and found to be consistent with zero within uncertainties, providing no evidence for a measurable residual detector bias. The corrections for TPC tracking reconstruction and TOF matching efficiencies were found to have a negligible effect on $dv_1/dy$ and were therefore not applied.

\begin{figure}[htbp]
\centering
\includegraphics[width=\columnwidth]{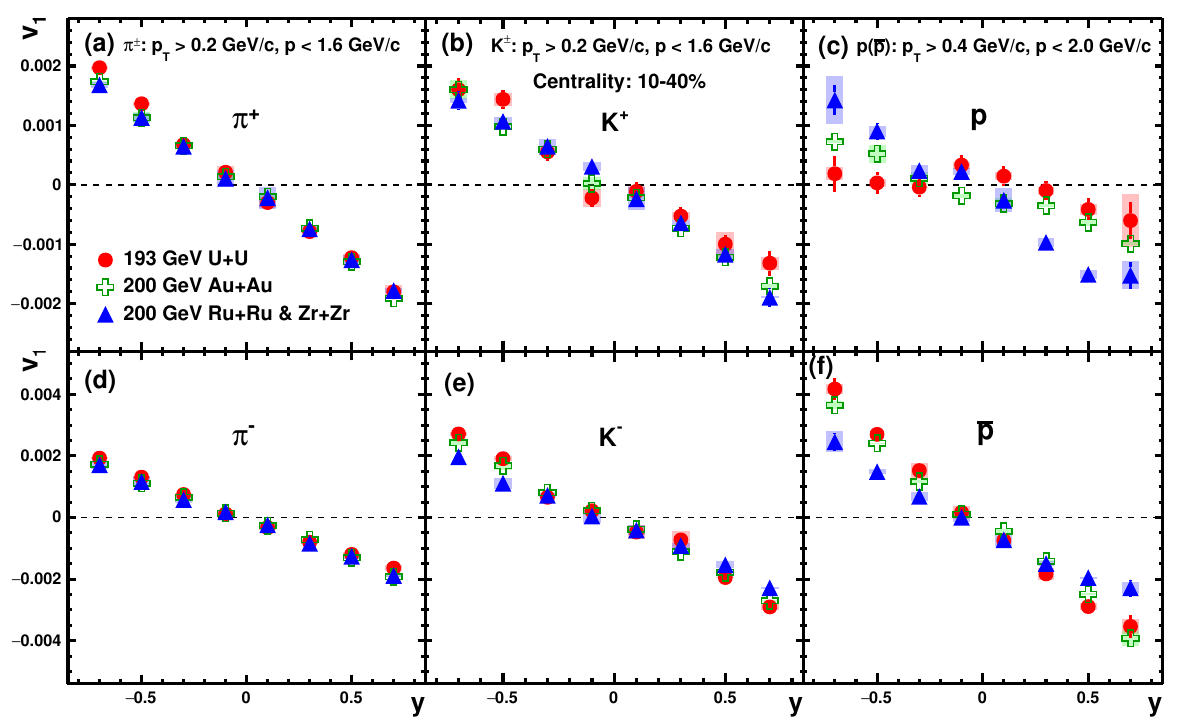}
\caption{$v_{1}(y)$ for $\pi^{\pm}$, $K^{\pm}$, $p$, and $\bar{p}$ in 10--40\% Au+Au and isobar (Ru+Ru and Zr+Zr) collisions at $\sqrt{s_{\mathrm{NN}}}$ = 200~GeV, and U+U collisions at 193~GeV. The horizontal bars and shaded bands denote statistical and systematic uncertainties, respectively.}
\label{fig1}
\end{figure}
%

\section*{Results and Discussion}

\subsection*{Rapidity dependence of $v_{1}$}
Figure~\ref{fig1} shows $v_{1}(y)$ for $\pi^{\pm}$, $K^{\pm}$, $p$, and $\bar{p}$ in the 10--40\% central Au+Au and isobar (Ru+Ru and Zr+Zr) collisions at $\sqrt{s_{\mathrm{NN}}}$=200~GeV, as well as U+U collisions at 193~GeV. In our analysis, the Ru+Ru and Zr+Zr results were examined separately and found to be consistent within experimental uncertainties. Therefore, the results are presented as combined isobar measurements unless otherwise specified. In general, $v_{1}(y)$ exhibits a negative slope within the TPC acceptance for all particle species. A clear system-size ordering is observed for protons and antiprotons, whereas the corresponding ordering for pions and kaons is not significant within the current uncertainties. The slope $dv_{1}/dy$ is extracted by performing a linear fit within $|y|<0.8$, constrained to pass through the origin, using the function $v_{1}(y) = (dv_1/dy)\,y$. 

\begin{figure}[tbhp]
\centering
\includegraphics[width=\columnwidth]{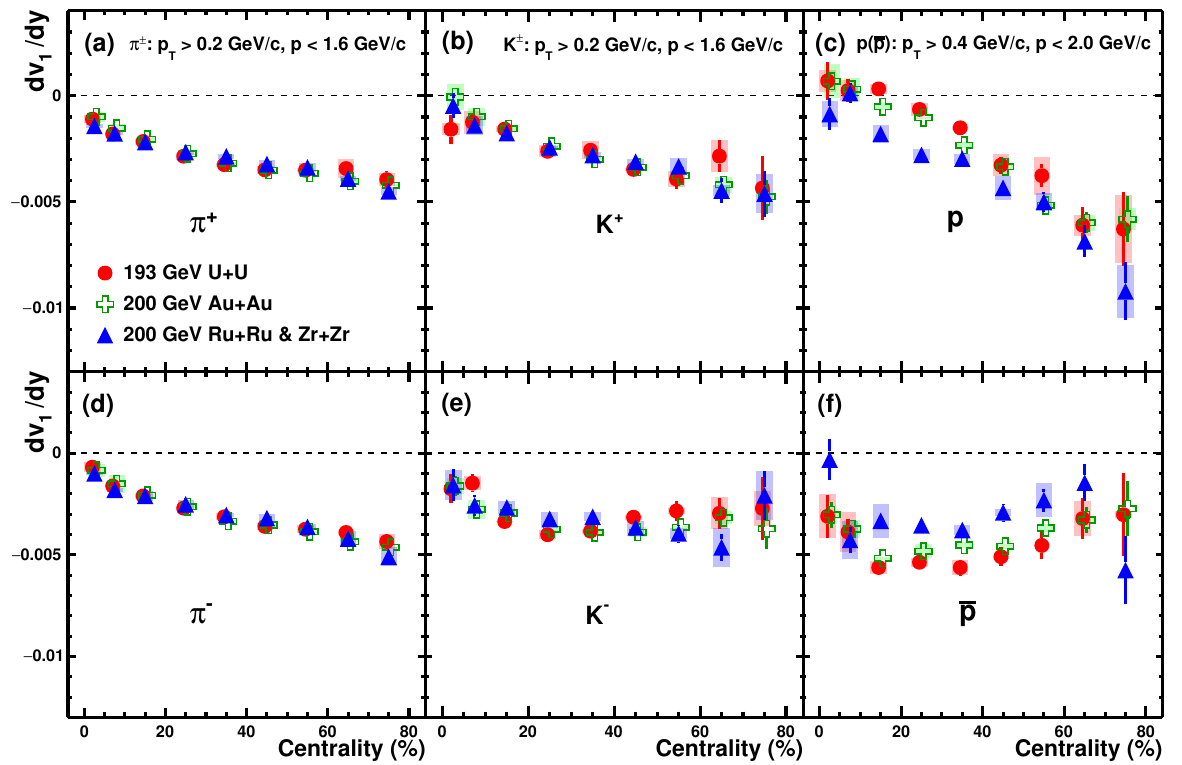}
\caption{$dv_{1}/dy$ vs centrality for $\pi^{\pm}$, $K^{\pm}$, $p$, and $\bar{p}$ in Au+Au and isobar (Ru+Ru and Zr+Zr) collisions at $\sqrt{s_{\mathrm{NN}}}$ = 200~GeV, and in U+U collisions at 193~GeV. Some data points are slightly shifted horizontally for clarity. The horizontal bars and shaded bands denote statistical and systematic uncertainties, respectively.}
\label{fig2}
\end{figure}

\subsection*{Centrality dependence of $dv_{1}/dy$}

Figure~\ref{fig2} presents the extracted $dv_{1}/dy$ values for all species under study as functions of centrality. For $\pi^{+}$ and $\pi^{-}$ at a given centrality, the $dv_{1}/dy$ values are negative and consistent across all collision systems, indicating no dependence on system size. Similarly, $K^{+}$ and $K^{-}$ exhibit $dv_{1}/dy$ values that agree within uncertainties across systems. These observations align with the previously reported system-size independence of $v_{1}$ for inclusive charged hadrons at RHIC~\cite{STAR:2008jgm}, which helped motivate the tilted fireball framework in hydrodynamic modeling~\cite{Bozek:2010bi}. In contrast, for midcentral (10–40\%) collisions, $p$ and $\bar{p}$ show a clear system-size dependence. For protons, the magnitude of $dv_{1}/dy$ follows a distinct ordering: U+U~$>$~Au+Au~$>$~isobar (Ru+Ru, Zr+Zr) collisions. For antiprotons, the magnitude of $dv_{1}/dy$ follow an inverse ordering. The contrasting behavior motivates examining their particle-antiparticle difference and sum to separate the particle-antiparticle-dependent and common components of directed flow.

For protons and antiprotons, the particle-antiparticle difference, $\Delta(dv_1/dy)$, involves particles with opposite electric charges and baryon numbers and is therefore sensitive to baryon transport and electromagnetic-field effects. In contrast, the particle-antiparticle sum, $\sum(dv_1/dy)$, characterizes the particle-antiparticle-symmetric component of directed flow. Model calculations in Ref.~\cite{Parida:2025ddt} find this sum to be relatively insensitive to variations in electrical conductivity and baryon diffusion, suggesting that it may provide constraints on the bulk evolution within this model framework. We first focus on the particle-antiparticle difference, which highlights the particle-antiparticle splitting.

\begin{figure}[htbp]
\centering
\includegraphics[width=\columnwidth]{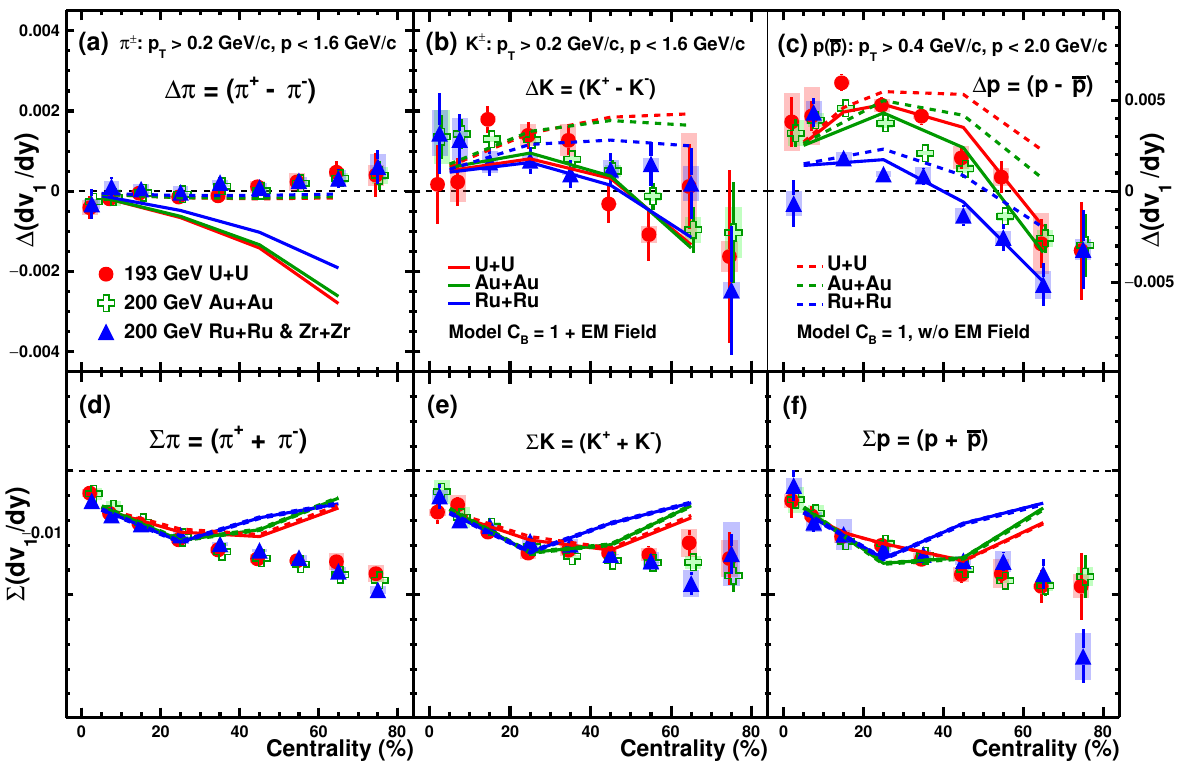}
\caption{(a--c) Particle-antiparticle difference $\Delta (dv_{1}/dy)$ and (d--f) sum $\sum (dv_{1}/dy)$ as functions of centrality for pions, kaons, and protons in Au+Au and isobar (Ru+Ru and Zr+Zr) collisions at $\sqrt{s_{\mathrm{NN}}}$ = 200~GeV, and U+U collisions at 193~GeV. For comparison, hydrodynamic model calculations incorporating baryon transport are shown with (solid curves) and without (dashed curves) the inclusion of electromagnetic fields~\cite{Parida:2025ddt} for Au+Au, U+U, and Ru+Ru collisions. Some data points are slightly shifted horizontally for clarity. The Au+Au and isobar $\Delta (dv_{1}/dy)$ are taken from Ref.~\cite{STAR:2023jdd}. The horizontal bars and shaded bands denote statistical and systematic uncertainties, respectively.}
\label{fig3}
\end{figure}

Figures~\ref{fig3}(a--c) show the centrality dependence of $\Delta(dv_{1}/dy)$ for pions, kaons, and protons, respectively. For pions and kaons, the values are consistent across systems within uncertainties. In contrast, protons exhibit a clear system-size dependence, most pronounced in mid-central collisions. To quantify the system-size dependence in 10--40\% centrality, we perform a joint $\chi^2$ test of the proton $\Delta(dv_1/dy)$ values in Au+Au, U+U, and isobar collisions across three centrality bins. The test evaluates the consistency of the Au+Au and U+U results with the isobar results, accounting for the shared isobar reference in the two differences. Statistical and systematic uncertainties are added in quadrature, assuming uncorrelated uncertainties among the three collision systems and across centrality bins. The resulting $\chi^2/\mathrm{NDF}=84.3/6$ indicates a significant system-size dependence. In peripheral collisions, $\Delta(dv_{1}/dy)$ becomes negative, although differences among the three systems are not significant within the present uncertainties. Notably, a nonzero splitting persists in the most central (0-5\%) Au+Au and U+U collisions but is consistent with zero in isobar collisions. The hydrodynamic calculations discussed below suggest that baryon stopping and transport play a dominant role in the proton splitting in central collisions, where the electromagnetic-field contribution is relatively small, while both mechanisms contribute in mid-central and peripheral collisions~\cite{Parida:2025ddt,Demircik:2026ctl}.

To further investigate the system-size and centrality dependence of $\Delta(dv_{1}/dy)$, we compare the measurements in Au+Au, U+U, and isobar (Ru+Ru and Zr+Zr) collisions with hydrodynamic calculations incorporating an initially inhomogeneous net-baryon distribution, baryon diffusion, and electromagnetic effects~\cite{Parida:2025ddt}. In this framework, the strength of baryon diffusion is controlled by the dimensionless parameter $C_B$, while the electromagnetic contribution depends on the QGP electrical conductivity $\sigma_{\rm el}$. The model reproduces the system-size and centrality dependence of the proton splitting and captures the observed trends for kaons, although calculations excluding electromagnetic fields better describe the pion results. For protons, the combined $\chi^2/N$ ($N$ is the number of data points) is approximately $2.5$ with electromagnetic fields, compared with $9.1$ without them, with statistical and systematic uncertainties added in quadrature. These results indicate that electromagnetic effects improve the description of the proton data within this model framework.

A complementary two-component hydrodynamic approach was recently reported in Ref.~\cite{Demircik:2026ctl}, where the proton-antiproton directed-flow splitting arises from the interplay of baryon stopping and electromagnetic effects and exhibits a system-size dependence between Au+Au and U+U collisions. Unlike Ref.~\cite{Parida:2025ddt}, which dynamically evolves an inhomogeneous net-baryon density with diffusion, this approach encodes baryon stopping through a spatially dependent baryon chemical potential at freeze-out.

In both frameworks, electromagnetic effects are incorporated without a fully coupled relativistic magnetohydrodynamic (MHD) evolution of the electromagnetic fields and the medium at the partonic level. In Ref.~\cite{Parida:2025ddt}, these effects are treated perturbatively at hadronic freeze-out. The observed trends can help constrain the modeling of baryon stopping, transport and diffusion, as well as the electromagnetic response of the medium, although the quantitative interpretation remains model dependent. Further progress will require a self-consistent treatment of the electromagnetic fields and the medium within an MHD framework~\cite{Nakamura:2022ssn,Benoit:2025amn}.

Figures~\ref{fig3}(d--f) show the particle-antiparticle sum $\sum (dv_{1}/dy)$ for pions, kaons, and protons in Au+Au, isobar, and U+U collisions. We observe that $\sum (dv_{1}/dy)$ remains consistent across the three systems for all particle species, indicating little or no system-size dependence within uncertainties. A joint $\chi^2$ test of the proton sum in the 10--40\% centrality interval yields $\chi^2/\mathrm{NDF}=1.08/6$, indicating no significant system-size dependence within the present uncertainties. The observed weak system-size dependence is qualitatively reminiscent of the previously reported system-size independence of directed flow for inclusive charged hadrons at RHIC~\cite{STAR:2008jgm,STAR:2011gzz}, although the observables are different. The weak system-size dependence of the sum provides an experimental constraint on theoretical descriptions of directed-flow generation. Its behavior is consistent with a common contribution from bulk evolution and collision geometry, as expected in a tilted-source picture~\cite{Bozek:2010bi}. This consistency suggests that the bulk contributions to directed flow are comparable across the three collision systems, despite their differences in nuclear structure and collision energy. This system-size-independent behavior is qualitatively reproduced by the hydrodynamic model, although deviations in peripheral collisions suggest the need for further refinements.

\subsection*{Transverse momentum dependence of $v_{1}$}
\begin{figure}[htbp]
\centering
\includegraphics[width=\columnwidth]{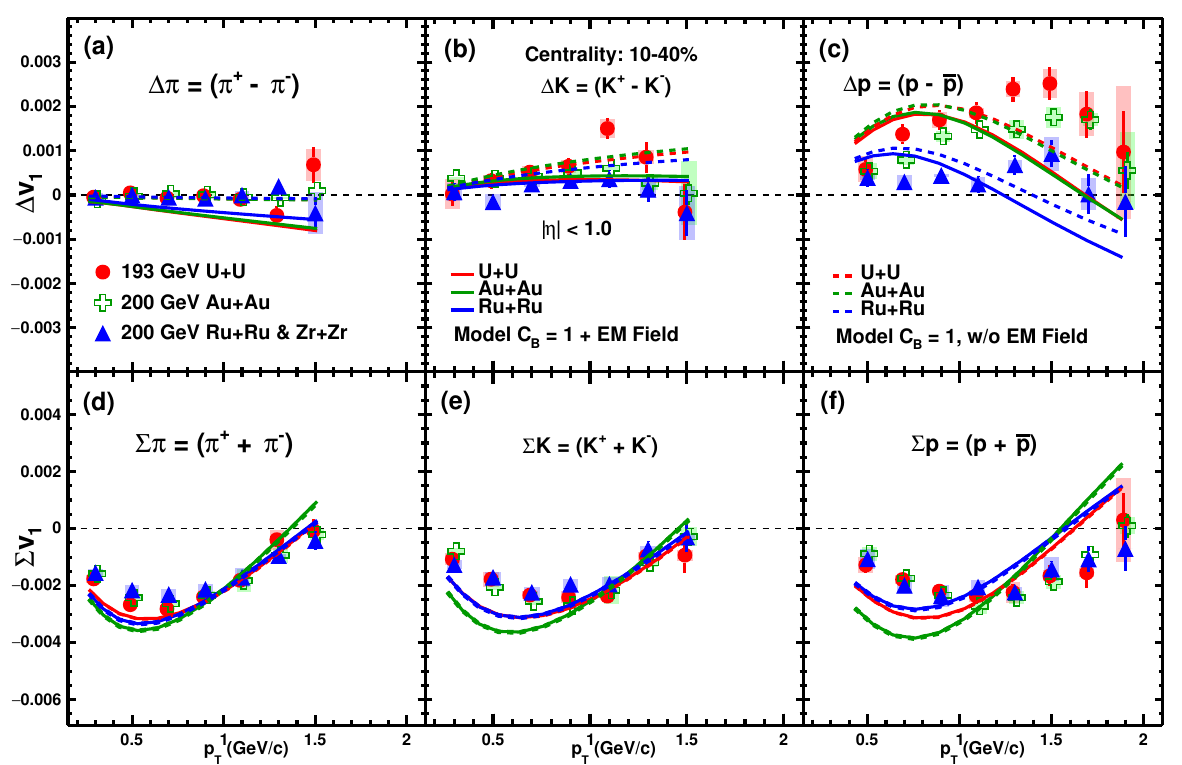}
\caption{(a--c) Particle-antiparticle difference $\Delta v_{1}$ and (d--f) sum $\sum v_{1}$ as functions of $p_{T}$ near mid-rapidity ($|y| < 1$) for pions, kaons, and protons in 10--40\% Au+Au and isobar (Ru+Ru and Zr+Zr) collisions at $\sqrt{s_{\mathrm{NN}}}$ = 200~GeV, and U+U collisions at 193~GeV. For comparison, hydrodynamic model calculations incorporating baryon transport are also shown, with (solid curves) and without (dashed curves) electromagnetic fields~\cite{Parida:2025ddt}. Some data points are slightly shifted horizontally for clarity. The horizontal bars and shaded bands denote statistical and systematic uncertainties, respectively.}
\label{fig4}
\end{figure}

The $p_{T}$-dependent $v_{1}$ is analyzed using the nominal rapidity interval $|y|<1.0$, with the effective rapidity acceptance varying with $p_{T}$ and particle species due to the $|\eta|<1.0$ selection and detector acceptance. Since the rapidity-odd component satisfies $v_{1}^{\mathrm{odd}}(-y,p_{T})=-v_{1}^{\mathrm{odd}}(y,p_{T})$, the measured $v_{1}$ values at negative rapidity are multiplied by $-1$ before averaging over the rapidity interval. Figure~\ref{fig4} shows the $p_{T}$ dependence of the particle-antiparticle difference $\Delta v_{1}$ (a--c) and sum $\sum v_{1}$ (d--f) for pions, kaons, and protons in 10--40\% central collisions across the three systems studied. The $p_{T}$ dependence provides additional sensitivity to the relative contributions of baryon transport and electromagnetic fields. For protons, $\Delta v_{1}$ exhibits a system-size ordering throughout the measured $p_{T}$ range, whereas $\Delta v_{1}$ for pions and kaons and $\sum v_{1}$ for all particle species show minimal dependence on system size. Hydrodynamic model calculations in Ref.~\cite{Parida:2025ddt} show that, in the absence of baryon diffusion ($C_{B}=0$), the splitting remains positive across the studied $p_{T}$ range. With baryon diffusion included ($C_{B}=1$), a sign change develops near $p_{T} \sim 2~\mathrm{GeV}/c$. For $\Delta v_{1}$, the calculations with and without electromagnetic fields show relatively small differences at low $p_{T}$, while the difference becomes increasingly pronounced at higher $p_{T}$, indicating a growing sensitivity to electromagnetic-field effects. The effective rapidity coverage is accounted for in the model comparisons by using a comparable rapidity intervals for each $p_{T}$ and particle species. These calculations qualitatively capture the system-size dependence for baryons, although quantitative differences persist. The precision and systematic trends observed in the data offer valuable input for refining model parameterizations.

\section*{Summary}

In summary, we report the STAR measurement of $v_{1}$ and its slope ($dv_{1}/dy$) for $\pi^{\pm}$, $K^{\pm}$, and $p(\bar{p})$, as well as their particle-antiparticle sum $\sum(dv_{1}/dy)$ and difference $\Delta(dv_{1}/dy)$ in Au+Au and isobar (Ru+Ru and Zr+Zr) collisions at $\sqrt{s_{\mathrm{NN}}} = 200$~GeV, and in U+U collisions at 193~GeV at RHIC. The $dv_{1}/dy$ values for mesons (pions and kaons) show little system-size dependence, whereas protons and antiprotons exhibit a clear system-size dependence with opposite ordering. No significant system-size dependence is observed in the particle–antiparticle sum of $v_1$ for either mesons or baryons, indicating that the system-size-dependent contributions to particle and antiparticle $v_1$ are approximately opposite in sign and similar in magnitude. This separation between the largely system-independent sum and the system-dependent proton-antiproton splitting is consistent with a picture in which the common directed-flow component originates from a tilted source, while the particle-antiparticle-dependent component arises from the interplay of baryon transport and electromagnetic-field effects. These measurements provide a simultaneous observation of system-size dependence in the directed flow of protons, antiprotons, and their difference $\Delta v_{1}$. Hydrodynamic calculations incorporating an initially inhomogeneous net-baryon distribution, baryon diffusion, and electromagnetic-field effects with a finite electrical conductivity qualitatively reproduce the observed trends, particularly for protons. Comparisons with these calculations suggest that baryon stopping and transport play an important role in central collisions, while electromagnetic effects may become more influential toward mid-central and peripheral collisions. These measurements provide new input for constraining descriptions of baryon transport and diffusion and the electromagnetic response of hot and dense QCD matter.

\section*{Acknowledgements}

We thank the RHIC Operations Group and SCDF at BNL, the NERSC Center at LBNL, and the Open Science Grid consortium for providing resources and support.  This work was supported in part by the Office of Nuclear Physics within the U.S. DOE Office of Science, the U.S. National Science Foundation, National Natural Science Foundation of China, Chinese Academy of Science, the Ministry of Science and Technology of China and the Chinese Ministry of Education, NSTC Taipei, the National Research Foundation of Korea, Czech Science Foundation and Ministry of Education, Youth and Sports of the Czech Republic, Hungarian National Research, Development and Innovation Office, New National Excellency Programme of the Hungarian Ministry of Human Capacities, Department of Atomic Energy and Department of Science and Technology of the Government of India, the National Science Centre and WUT ID-UB of Poland, German Bundesministerium f\"ur Bildung, Wissenschaft, Forschung and Technologie (BMBF), Helmholtz Association, Ministry of Education, Culture, Sports, Science, and Technology (MEXT), Japan Society for the Promotion of Science (JSPS), and Agencia Nacional de Investigacion y Desarrollo de Chile (ANID), Chile.



\bibliographystyle{elsarticle-num-names}
\bibliography{reference.bib}

\end{document}